\documentclass[10pt]{article}

\usepackage[utf8]{inputenc}	
\usepackage[T1]{fontenc}
\usepackage[left=1.45in,right=1.45in,bottom=1in,top=1in]{geometry} 
\usepackage{makeidx}         
\usepackage{graphicx}        
\usepackage{multicol}        
\usepackage[bottom]{footmisc}
\usepackage[colorlinks = true,
            linkcolor = blue,
            urlcolor  = blue,
            citecolor = blue,
            anchorcolor = blue]{hyperref}
\usepackage{amsmath,amssymb}

\usepackage{lipsum}
\usepackage{tikz}
\usepackage{pgfplots}
\usepackage{pgfplotstable}
\usepackage{booktabs,colortbl}
\usepackage{authblk}
\usepackage{xspace}
\usepackage{microtype}

\usetikzlibrary{shadows,calc,spy}
\newcommand\bs\boldsymbol

\definecolor{green}   {RGB}{ 87 171  39}
\definecolor{green-10}{RGB}{242 247 236}
\definecolor{orange}   {RGB}{246 168   0}
\definecolor{orange-10}{RGB}{255 247 234}
\definecolor{red}   {RGB}{204   7  30}
\definecolor{red-10}{RGB}{250 235 227}

\usepackage{anyfontsize} %

\usepackage{xcolor}     
\usepackage[section]{placeins}      
\usetikzlibrary{arrows.meta,shapes.geometric,calc,positioning}
\usepackage{tikzit}             
\tikzstyle{new style 0}=[fill=black, draw=black, shape=circle, scale=0.4]
\tikzstyle{new edge style 0}=[draw=black,thick, Stealth-]
\usepackage{siunitx}
\DeclareSIPrefix\micro{\text{\textmu}}{-3}

\definecolor{clr1}{RGB}{123,50,148}
\definecolor{clr2}{RGB}{194,165,207}
\definecolor{clr3}{RGB}{166,219,160} %
\definecolor{clr4}{RGB}{0,136,55} %

\usetikzlibrary{external}
\tikzset{external/force remake}
\title{A Space-Time Error Estimator for Compressible Flow Simulation with the Finite Element Method}

\author{Patrick Antony\thanks{\href{mailto:antony@cats.rwth-aachen.de}{\texttt{antony@cats.rwth-aachen.de}}}}
\author{Gereon Kornmaier}
\author{Marek Behr}
\author{Norbert Hosters}

\affil{Chair for Computational Analysis of Technical Systems (CATS), RWTH Aachen University, Aachen, Germany}

\begin{document}
\maketitle
\abstract{Compressible flows occur in several phenomena important to industrial applications like cavitation bubbles in rotary pumps,
bubble curtains in alkaline water electrolyzers, and combustion sprays
in jet engines. Studying them can help understand and optimize tools and machines.
With computer simulation, expensive experiments can be avoided and insights obtained that are unavailable with measurement technology.
With space-time finite elements, discretizations of engineering problems can be tuned to have spatial and temporal accuracy in critical regions, while staying efficient in regions with lower accuracy requirements.
Oftentimes, refinement relies on expert knowledge, requiring manual adjustments to capture accurate results in an efficient way.
This work presents a method to steer refinement automatically to reduce expensive manual interventions in a robust manner.}

\maketitle

\section{Introduction}\label{sec1}
While many fluids can be assumed to be incompressible, a property that allows for simplified equations and reduced degrees of freedom in the isothermal case, industry applications like blow-by gas flow in internal combustion engines, cavitation on ship propellers, and hydrogen bubble growth in electrolyzers fall into the category of compressible fluid flow.
Technical improvements in these areas are facilitated by simulation methods that are accurate in a predictable way, fast, and robust.
Compressible fluid flow is typically described by the compressible version of the Navier-Stokes equations, which form a system of advection-diffusion-reaction equations with hyperbolic character.
The finite element method can be used to solve these equations.
Equal-order discretization for all solution fields simplifies implementation but requires additional steps to yield converging solutions, i.e., P1P1 elements violate the LBB condition \cite{donea_finite_2003}. 
Here, we use residual-based stabilization of the flow equations \cite{von_danwitz_simplex_2019,xu_compressible_2017}.
For the temporal discretization of the transient coupled problems, one typically uses semi-discrete methods like the method of lines or the method of Rothe.
In this work, we use finite elements in space and time, as this enables adaptive coarsening or refinement in time and space for simplex meshes~\cite{antony_adaptive_2026,behr_simplex_2008, kornmaier_adaptive_2026}.

Compared to academic benchmark cases, industrial geometries of interest can be larger than the fluid characteristic length, but inhomogeneous in the distribution of interesting flow features and strong gradients in space and time.
Adaptive refinement can reduce computational time compared to uniform methods by coarsening the mesh for space-time regions with low estimated error \cite{kornmaier_adaptive_2026}.

\begin{figure*}
    \centering
        \begin{minipage}[t]{0.875\textwidth}
        \centering
        \includegraphics[width=\textwidth]{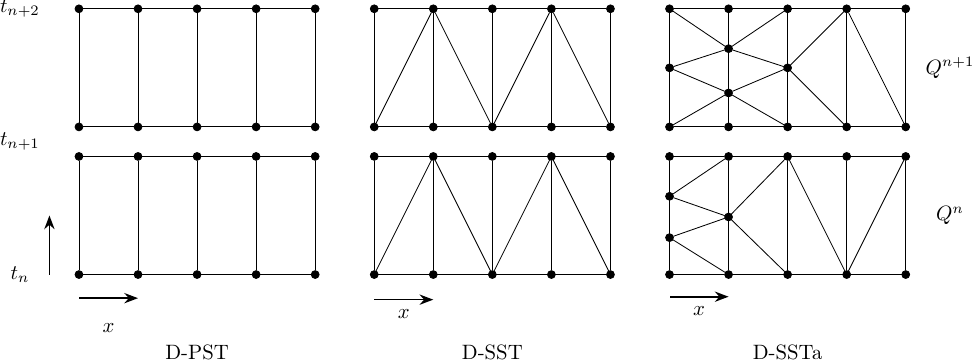}
        \caption{Different types of space-time meshes. The gap between nodes at time level $t_{n+1}$ is inserted for visual clarity.}
        \label{fig:STMeshes}
        \end{minipage}
    \end{figure*}

We distinguish here between two different types of space-time finite element meshes based on how they are generated and refined (see Fig. \ref{fig:STMeshes}):
Discontinuous-in-time prismatic space-time (D-PST) meshes (called flat space-time in \cite{von_danwitz_simplex_2019}) are easy to generate by forming the tensor product of each spatial element with the time interval.
The resulting mesh is then structured in time and thus does not allow for adaptive meshing in time. 
Discontinuous-in-time simplex space-time (D-SST) meshes can, for example, be generated from the former by subdividing each element into simplex elements using the method from \cite{behr_simplex_2008}.

The reference also introduces how to adaptively insert additional nodes between the upper and lower time levels, resulting in adaptive refinement in time. 
We call the versions with mesh adaptivity D-PSTa and D-SSTa, respectively.  

This method was used successfully for compressible gas flows with refinement regions determined by expert knowledge \cite{von_danwitz_simplex_2019}, and based on the fluid-fluid interface in two-phase flows \cite{antony_adaptive_2026,karyofylli_simplex_2019, wendling_cae_2021}.
In this work, we extend this approach with a compressible two-phase flow error estimator in space and time for unknown flow fields. 

Besides auxiliary fields (like the level-set) or expert knowledge, mesh adaptation can be driven by error estimation  based on solution features (heuristic-based) or adjoint problems. While the latter approach gives more efficient results \cite{vivarelli_review_2025}, it can be difficult to derive and implement for non-linear equations and time-dependent problems.
Feature-based error estimators are less complex to develop and do not require an additional adjoint problem to be solved.
Several error indicators can be used for compressible flow based on the Hessian of the Mach number \cite{vivarelli_review_2025}, or the Hessian of a mixture of variables \cite{castro-diaz_anisotropic_1997}.
For a variational multi-scale method, the unresolved fine scales can be used to compute an error estimator \cite{bayona-roa_variational_2018}.
Zienkiewicz and Zhu introduced an easy-to-compute error estimator (``ZZ estimator'') based on the difference between the finite element solution gradient and a recovered gradient \cite{zienkiewicz_simple_1987}, which does not need (potentially noisy) higher-order derivatives like the Hessian-based methods.
Hessian-based and ZZ-like estimators can use directional information to enable anisotropic mesh refinement.
The ZZ estimator was used for mesh adaptation in space and time for the scalar advection-diffusion equation \cite{kornmaier_adaptive_2026}.

This work extends previous approaches for simplex space-time mesh adaptation by introducing a ZZ-like error estimator for the compressible Navier-Stokes equation, extending the refinement potential to single- and two-phase flow with inhomogeneous flow conditions like shocks. 
Section \ref{sec2} describes the equations used in this work, as well as the FEM formulation to solve them, followed by the mesh adaptation scheme.
Section \ref{sec3} presents results for a case with an analytic solution used for verification; a more complex 2D case with shocks, to investigate scaling and efficiency of the refinement; and a 3D case to show the capabilities of the error estimator for bubble curtain flow. A conclusion and outlook follow.
\FloatBarrier
\section{Materials and  Methods}\label{sec2}
This section first introduces the mathematical problem description of compressible two-phase flow, followed by the motivation and definition of the new error estimator used for adaptive refinement.

\subsection{Problem Description}
We describe the two-phase flow by the compressible Navier-Stokes equations following \cite{von_danwitz_simplex_2019,antony_adaptive_2026}, on the domain $\Omega$ over a period $[0,t_f]$.
The space-time extent of the computational domain (see Fig. \ref{fig:STMeshes}) is then $Q = \Omega \times [0,t_{f}]$, which we split into $n_{ts}$ time-slabs $Q_n = \Omega \times [t_n, t_{n+1}]$ with $t_n = \frac{n \cdot t_f}{n_{ts}}$.

\subsubsection{Compressible Flow Equations}\label{sec:solveProblem}
The compressible Navier-Stokes flow equations form a hyperbolic system of equations 
\begin{eqnarray}
        \frac{\partial \rho}{\partial t} + \nabla \cdot (\rho \vec{u}) = 0 \; ,  \label{eq:strongMass} \\
        \frac{\partial (\rho \vec{u})}{\partial t} + \nabla \cdot [(\rho \vec{u}) \otimes  \vec{u}] -\nabla  \cdot \boldsymbol{\tau} = \vec{f} \; , \label{eq:strongMomentum}\\ 
        \frac{\partial (\rho e_{\text{tot}})}{\partial t} + \nabla \cdot(\rho e_{\text{tot}} \vec{u} + p \vec{u} -\boldsymbol{\tau} \vec{u} + \vec{q}) = 0,
        \label{eq:strongEnergy}
\end{eqnarray}
for the conservative variables $ \vec{Y} = \rho (1,\vec{u}, e_{\text{tot}})$ (mass, momentum, and energy density), where $\boldsymbol{\tau}$ is the viscous stress tensor and $\vec{q}$ is the heat flux.
The system of equations is solved here for the vector of pressure-primitive variables $\vec{U} = (p, \vec{u}, T)$, 
consisting of pressure $p$, velocity $\vec{u}$, and temperature $T$.
The components of the velocity vector $\vec{u}$ are denoted $u$ and $v$ for two spatial dimensions, and $u,v,$ and $w$ for three.
Dirichlet boundary conditions are applied for velocity on no-slip walls and temperature on all walls.
For the definition of the volume forces $\vec{f}$ in the momentum equation and the ideal gas closure law, we refer to \cite{antony_adaptive_2026,antony_multiphase_2024}.

With appropriate test and trial spaces $\mathcal{S}_{h,n}$ and $\mathcal{V}_{h,n}$ from \cite{von_danwitz_simplex_2019}, the weak form for Eqns. \ref{eq:strongMass} to 
\ref{eq:strongEnergy} read:
for all $W^h \in \mathcal{V}_{h,n}$, find $\vec{Y}^h \in \mathcal{S}_{h,n}$ such that
\begin{eqnarray}
        0 = \int_{Q_n} \vec{W}^h \cdot \left[ \vec{A}_0 \vec{Y}_{,t}^h + \left( \vec{A}^{\text{adv\ p}}_i + \vec{A}_i^{\text{sp}}\right)\vec{Y}_{,i}^h\right] \text{D} Q \label{eq:weakAdvIsh}\\
        + \int_{Q_n} \vec{W}^h_{,i} \cdot \left[ \vec{K}_{ij} \vec{Y}_{,j}^h - \vec{A}_i^p \vec{Y}^h \right] \text{D} Q \label{eq:weakDiffIsh}\\
        + \int_{Q_n} \vec{W}_{,i}^h \cdot \hat{K}_\text{DC} \vec{A}_0 \vec{Y}_{,i}^h \quad \text{D} Q \label{eq:weakDC}\\
        + \int_{Q_n} \vec{W}^h \cdot \vec{f} \quad \text{D} Q \label{eq:weakForce}\\
        + \int_{P_n} \vec{W}^h \cdot \vec{H}(\vec{Y^h}) \text{D} P \label{eq:weakSurfTerms} \\
        + \int_{\Omega_l} \vec{W}^h(t^+_n) \cdot \left[ \vec{U}(\vec{Y}^j(t^+_n)) - \vec{U}(\vec{Y}^j(t^-_n)) \right] \text{D} \Omega \label{eq:weakJump}\\
        + \int_{Q_n} \left[ (\vec{\hat{A}}_m)^T \vec{W}^h_{,m} \right] \cdot \vec{\tau}_{\text{SUPG}} \quad \vec{\text{Res}}(\vec{Y}^h) \text{D} Q \; , \label{eq:weakStab}
\end{eqnarray}
where  $\vec{A}^{\text{adv\ p}}$ and $\vec{A}_i^p$ are derivatives of the advective fluxes without pressure and with just pressure, respectively, with respect to the pressure-primitive variables $\vec{Y}$.
$\vec{A}_i^{\text{sp}}$ and $\vec{K}_{ij}$ are the linearized coefficients of the stress power flux and diffusive fluxes, respectively, such that a product with the gradient of $\vec{Y}$ forms the flux vectors.
The terms in Eq. \ref{eq:weakDC} penalize discontinuities within the domain; for more details, see \cite{bazilevs_gas_2021}; the terms in \ref{eq:weakJump} penalize discontinuities between consecutive space-time slabs.
Equation \ref{eq:weakStab} includes the terms for the residual-based SUPG stabilization with residual $\vec{\text{Res}}$ and stabilization coefficient $\vec{\tau}_{\text{SUPG}}$.
For more details on these terms and boundary conditions, we refer to \cite{von_danwitz_simplex_2019}.

The system is closed with an ideal gas law.
Depending on the case, the  weak form is discretized using either D-PST or D-SST type discretizations.
Employing the Newton-Raphson method, the linearized system is assembled in parallel into a sparse matrix and right-hand side vector. We solve the linear system using restarted GMRES \cite{saad_gmres_1986}.

\subsubsection{Two-Phase Flow}
We use a level-set approach to capture the interface between the two fluid phases inside the fluid domain:
The interface is represented implicitly through the zero-iso-contour set of a signed-distance function $\phi$, which is advected as 
\begin{equation}
\frac{\partial\phi}{\partial t}+\nabla \cdot \left( \phi \vec{u} \right)  = 0
\label{eq:levelSetTransport}
\end{equation}
in an iteratively staggered scheme after each Newton iteration of the  compressible Navier-Stokes solver.
 The signed distance property is lost through the advection step but is restored with a re-distancing step in a narrow band around the interface.
 From the level-set, the material properties are interpolated between the two phases as in \cite{olsson_conservative_2005} with a smoothing function 
\begin{equation}
f(x) = f_1(x) + (f_2(x)-f_1(x))  \left( \frac{1}{2}+ \frac{\phi(x)}{2 \epsilon} + \frac{\sin(\frac{\pi \phi(x)}{\epsilon})}{2 \pi} \right)
\label{eq:LevelSetParameterSmoothing}
\end{equation}
when $\phi \in [-\epsilon, \epsilon]$ and decided by the sign of $\phi$ otherwise. Here, $f_1(x)$ and $f_2(x)$ are sample material properties of the two phases, respectively, and $\epsilon$ is the interface thickness.
 Here,   $\epsilon$ is set to $3.125$ fine mesh element lengths to avoid discontinuities in the solution. 
 The weak problem form and implementation are documented in detail in \cite{karyofylli_simplex_2019}.

\subsection{Adaptive Mesh Refinement}
To adapt the computational mesh based on a solution, we follow the common steps of  solve, estimate, mark, and refine, to generate a mesh for the next time slab, using the solution of the previous slab as a heuristic for the accuracy requirements.
The estimation step is explained in the next section.
Various marking strategies can be employed with spatial and temporal estimators \cite{kornmaier_adaptive_2026}.
Here, we use $0.98$ Doerfler marking \cite{dorfler_convergent_1996} to mark nodes to be refined, unless noted otherwise.
\begin{figure*}
\centering
\begin{minipage}[t]{0.875\textwidth}
    \centering
    \includegraphics[width=\textwidth]{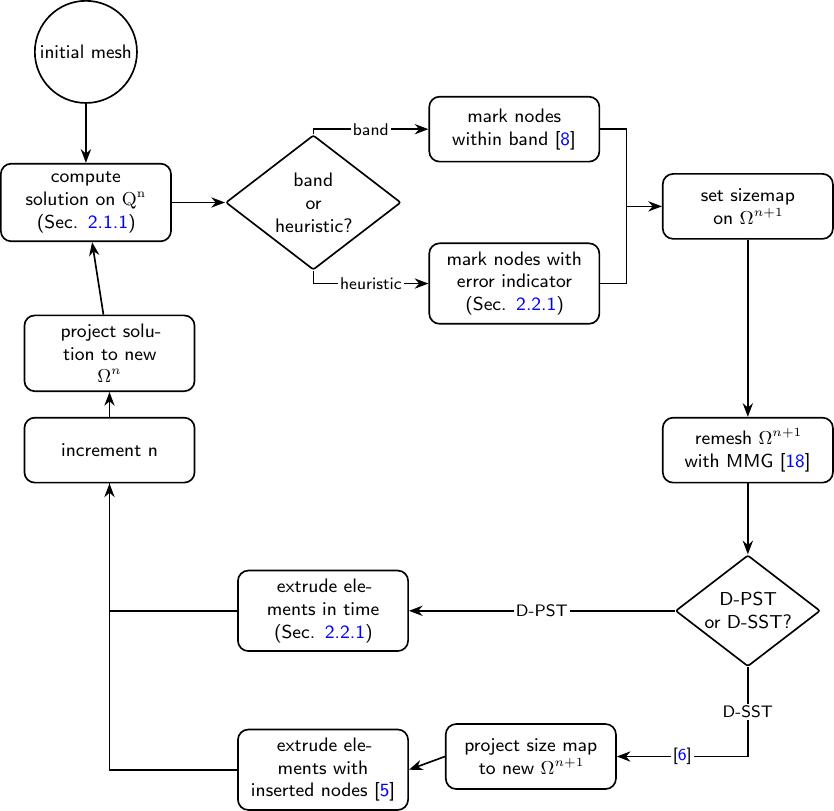}
    \caption{Mesh adaptation scheme.}
    \label{fig:remeshingChart}
\end{minipage}
\end{figure*}  
The refinement is done in two steps \cite{antony_adaptive_2026}:
First, the spatial mesh is adapted using the spatial error indicator and the MMG library \cite{balarac_tetrahedral_2022} (see Fig. \ref{fig:remeshingChart}). 
Second, the space-time mesh is generated using the temporal error indicator projected to the new spatial mesh and the mesh generation approach from  \cite{behr_simplex_2008}.
In this step, the number of inserted nodes in the time direction is chosen for every spatial node based on the marking strategy applied to the error indicator projected onto the spatially refined spatial mesh (see Fig. \ref{fig:remeshingChart}).
 Partitioning of the space-time mesh is performed using ParMetis \cite{karypis_parmetis_1997}. 

\subsubsection{Error indicator}
\label{sec:errorIndicator}
Two-phase flow typically requires refinement around the interface, using the  zero level set, or a threshold value of parameters at the interface, e.g., the ratio of specific heats.
For two-phase flows, these error indicators fail to indicate solution features like shocks away from the interface, so compressible indicators should be combined with two-phase flow indicators, unless a universal indicator can be found.
Since the formulation in this work is solved for pressure primitive variables, those are more convenient to compute since they are available directly, as opposed to the conservative variables, whose values and derivatives would have to be recomputed.

A ZZ-type local error indicator for pressure is straightforward to implement and captures discretization errors in the pressure gradient. 
However, in two-phase flows described by our one-fluid formulation, it fails to identify the regions of interest: 

Because the material law mapping primitive to conservative variables differs between the two phases, the indicator overestimates errors in the far field of the heavier phase relative to those near the fluid-fluid interface and within the lower-density phase.
A ZZ-like indicator based on the Cauchy stress offers another inexpensive heuristic. However, it tends to mark high-pressure regions, even when the fluid is stagnant, while failing to identify the fluid-fluid interface.

Temperature-based error indicators are also possible within the ZZ framework but are not considered here, as temperature is of secondary interest in the flow fields investigated.

Wang et al. \cite{wang_dynamic_2026} also investigate compressible two-phase flows in a space- and time-adaptive scheme, but use a finite volume and volume-of-fluid method and weighted Hessian entries of the conservative variables.
In this work, we focus on a ZZ-like error indicator based on the density variable.
The density affects all equations of the compressible Navier-Stokes equation system and has large gradients both at shocks and the fluid-fluid interface of two-phase flows.
Like in \cite{kornmaier_adaptive_2026, thompson_compressible-fluid_1972}, our version of the ZZ estimator uses the temporal direction of the gradient as well as the spatial directions.
To the authors' knowledge, this approach has not been published before for compressible two-phase flow. 

Despite the solver providing only pressure-primitive solution variables, the finite-element and recovered density gradient ($\hat{\nabla}\rho_h$ and $\hat{\nabla}\rho_h^{\star}$, respectively) are still easy to compute:
We define the local indicator for one element $e$ as 
\begin{equation}
    \eta_e = \left\lVert e^{\star}\right\rVert_{L_2(Q_{n}^{e})} = \sqrt{\int_{Q_{n}^{e}} \left(\hat{\nabla}\rho_h - \hat{\nabla}\rho_h^{\star} \right)^2dQ}.
\end{equation}
and the  global estimated error as
\begin{equation}
    \left\lVert e^{\star}\right\rVert^2_{L_2(Q_n)} = \sum_{e=1}^{n_e}  \eta_e^2 
\end{equation}
where $n_e$ is the number of elements.
Here, we use the square of a vector $(\bullet)^2$ in the sense of a dot product with itself.
We denote the spatial derivatives as $\nabla \bullet$ while $\hat{\nabla}\bullet$ contains also the temporal derivatives.
Using the ideal gas law, and using the quotient rule, the density gradient is
\begin{eqnarray} 
    \hat{\nabla} \rho &=  \frac{\hat{\nabla} p R_s T - p \left( T \hat{\nabla} R_s - R_s \hat{\nabla} T\right)}{R_s^2 T^2} \\
    &= \frac{\hat{\nabla} p}{R_s T} - \frac{p \hat{\nabla} R_s}{R_s^2 T} - \frac{p \hat{\nabla} T}{R_s T^2}
\end{eqnarray}
The gradient of the ideal gas constant is non-zero only in space directions in the transition zone around the fluid-fluid interface.
This transition depends on the smoothing function (Eq. \ref{eq:LevelSetParameterSmoothing}), which, in our case, and assuming $\lVert \nabla\phi^{\star}_h \rVert =1$ (since the level set field is re-distanced frequently),
\begin{equation}
\label{eq:specificGasGradDiffFull}
    \left\lVert{\nabla} R_{s,h} - {\nabla} R_{s,h}^{\star} \right\rVert = [[R_s]] \left( 1 + \cos{\frac{\pi \phi}{\epsilon}}\right) \frac{\left| \left\lVert{\nabla} \phi_h \right\rVert -1\right|}{2 \epsilon}
\end{equation}
close to the interface, or zero far away from it.
Here, $[[R_s]]$ is the jump in specific gas constant between the two phases.
The level set gradient enters through the material mixing law (see Eq. \ref{eq:LevelSetParameterSmoothing}).

We can assume a constant error in the specific gas constant gradient in the mixing band because of the difference between the smoothing function and a Heaviside-like jump in material properties. 
Instead of computing the finite element gradient of the level-set function, we can bound this term in the error indicator in the transition region with 
\begin{equation}
    [[R_s]] \left( 2 \pi\right) \frac{\left| \left\lVert{\nabla} \phi_h \right\rVert -1\right|}{\epsilon}
\end{equation}
near the interface.
This way, coarsening near the interface is reduced, since the local error indicator in that region is weighted by the error from smoothing the interface over coarse elements with an interface thickness $\epsilon$ tuned for small elements.
We denote the indicator with the latter simplification $\eta^B_e$ and the full version (in Eq. \ref{eq:specificGasGradDiffFull}) $\eta^A_e$.

The unscaled local contribution for the norm of $\hat{\nabla}\rho_h - \hat{\nabla}\rho_h^\star$ results from the primitive variables and their recovered gradients as
\begin{align} \label{eq:densityGradientTerms}
   & \left\lVert \hat{\nabla}\rho_h - \hat{\nabla}\rho_h^\star \right\rVert = \\
   & \left\lVert \frac{\hat{\nabla}p_h - \hat{\nabla}p_h^\star}{R_s T} 
    - \frac{p [[R_s]] \left( 1 + \cos{\frac{\pi \phi}{\epsilon}}\right) \left| \left\lVert{\nabla} \phi_h \right\rVert -1\right| }{2 \epsilon R_s^2 T} 
    - \frac{p \left( \hat{\nabla}T_h - \hat{\nabla}T_h^\star\right)}{R_s T^2}\right\rVert.
\end{align}
For cases with shocks and phase boundaries, the weighting between the middle term and the other two is crucial to identify both shock and phase boundary regions.
For the local indicator $\tilde{\eta}_e$, the element indicator is scaled with the global estimator as 
\begin{equation}
    \tilde{\eta}_e = \frac{\eta_e}{ \left\lVert e^{\star}\right\rVert_{L_2(Q_n)}}
\end{equation}
and averaged to nodal values among neighboring elements, then summed up over adjacent nodes in time to the corresponding nodes on the end-of-time-slab spatial (``top'') mesh, as in \cite{kornmaier_adaptive_2026}.
\label{sec:remeshing}  
  \label{sec:remeshingSpatialMeshDPST}  
Since we use the error indicator of the current solution as a heuristic to generate a mesh for the next time slab, we rely on the mesh size gradation to capture the transport of flow  features like shocks.
A more ideal heuristic would take this advection of interesting regions into account more reliably.
\section{Results and Discussion}\label{sec3}
The new error estimator is first verified in Sec. \ref{sec:PressurePulse} with a test case that has an analytical solution.
Efficiency indices are computed for mesh convergence in space and in time.
Then, the estimator is used on a two-dimensional test case that features a shock and a phase interface in Sec. \ref{sec:shockOnBubble}.
Lastly, we show the generalization to three spatial dimensions and relative timings for the simulation workflow.

\subsection{Pressure Pulse} \label{sec:PressurePulse}
To verify the error estimation, we use a pressure pulse benchmark test case introduced by \cite{thompson_compressible-fluid_1972} and described in \cite{von_danwitz_compressible_2021}.
It features an inviscid compressible flow in one spatial direction with an analytical solution up to the first occurrence of a shock.
Following the description of the setup in \cite{von_danwitz_compressible_2021} closely with a wavelength of $\qty{1}{\meter}$, we assume standard conditions 
\begin{equation}
    p_s = \qty{1e5}{\pascal},  \quad    T_s = \qty{273.15}{\kelvin}, \quad     a_s = \qty{331.29}{\meter \per \second}
\end{equation}
and initial condition $\vec{Y_0}(x)= (p_0,u_0,v_0,T_0)$ with 
\begin{align}
    p_0 &= p_s\left( 1+S(x)\right)^{\frac{2 \gamma}{\gamma -1}} \\ 
    u_0 &= \frac{2a_s}{\gamma -1} S(x) \\
    v_0 &= 0 \\
    T_0 &=  T_s \left(1+S(x) \right)^2 ,
\end{align}
based on a perturbation function $S(x)$
\begin{equation}
    S(x)= \frac{1}{24 \pi} \left[ 1- \cos\left(2 \pi x \right)\right] \cdot \left[ \mathcal{H}\left(x-1\right)-\mathcal{H}\left(x-2\right)\right],
\end{equation}
 with the Heaviside function $\mathcal{H}(x)$ and the speed of sound $a$
 \begin{equation}
     a = a_s \left(1+S(x)\right).
 \end{equation}
\begin{figure*}
    \centering
    \begin{minipage}[t]{0.875\textwidth}
    \centering
    \includegraphics[width=\textwidth]{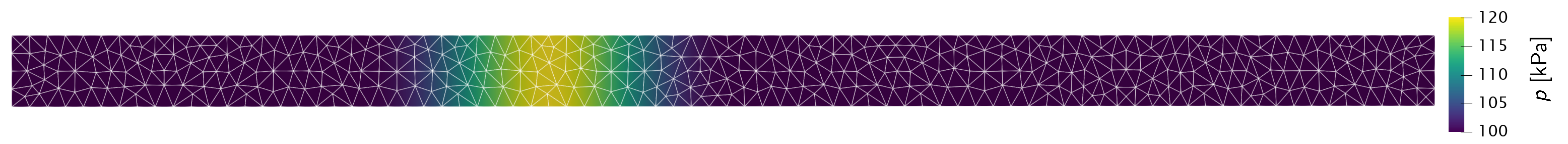}

    \includegraphics[width=\textwidth]{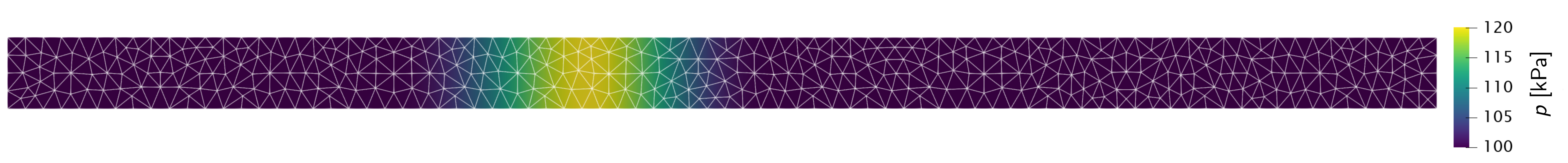}

    \includegraphics[width=\textwidth]{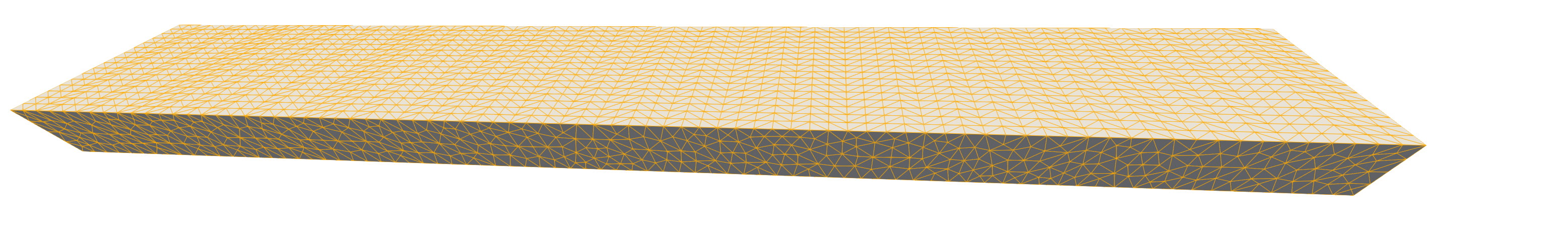}
    \caption{Simulated pressure results for the nonlinear advection of a pressure pulse. Initial condition (top) and result after one time slab (center) on the spatial domain with element edges in white, as well as space-time discretization (bottom) with element edges in orange.}
    \label{fig:pressurePulseRes}
    \end{minipage}
\end{figure*}
Figure \ref{fig:pressurePulseRes} displays the initial condition and final state of the pressure, as well as the space-time discretization of the computational domain.
In the peak region, the local Courant number would be $C\approx2.3$ for a semi-discrete scheme.

The analytical solution for final time $t_f = \frac{1}{a_s}$ is $\vec{Y}_0$ advected by $u+a$, which depends on the spatial coordinate $x$.
This solution is valid for $t\le t^*$, since at  $t^* = \frac{\gamma -1}{\gamma +1}\frac{12 }{ a_0} > t_f$,  characteristics from different starting values meet in the same position and the solution forms a shock.
The reference solution values are computed with the method of characteristics from the initial condition in an iterative approach with the linear wave solution as an initial guess.
The reference solution gradient is computed using finite differences with a small perturbation in each space and time direction.
This allows us to compute the analytical density gradient $\hat{\nabla} \rho$ and true error $e_h = \hat{\nabla}\rho -\hat{\nabla}\rho_h $.

\subsubsection{Efficiency Index for the Density-based Error Estimator}
The error indicator can use components of the density gradient in arbitrary weighting. This means we can construct an indicator like with a classical space-only ZZ estimator (now referred to as a spatial estimator), but also a version that only takes the temporal derivatives into account (a temporal estimator). 

We define the efficiency index $\Theta$ like in \cite{kornmaier_adaptive_2026,zienkiewicz_simple_1987}, written for this problem as 
\begin{equation}
    \Theta = \frac{\left\lVert e^\star_h\right\rVert_{L^2}}{\left\lVert e_h\right\rVert_{L^2}} .
\end{equation}
\begin{figure}
    \centering
    \begin{minipage}[t]{0.875\textwidth}
    \centering
    \includegraphics[width=0.49\textwidth]{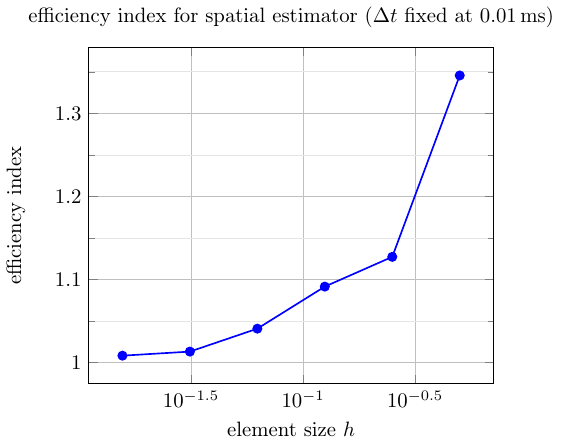}
    \includegraphics[width=0.49\textwidth]{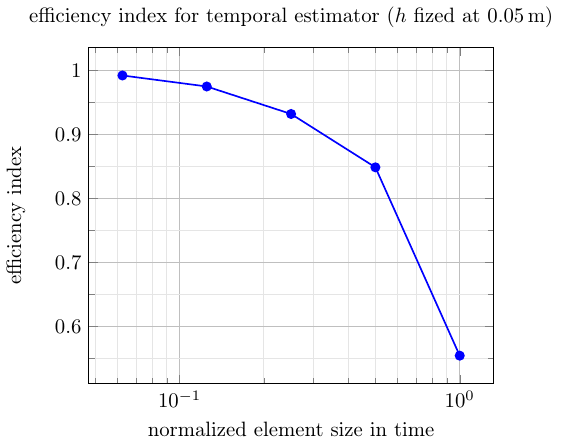}
    \caption{Efficiency index over space and time refinement for the density variable.}
    \label{fig:pressurePulseEfficiency}
\end{minipage}
\end{figure}
The efficiency index for the ZZ error estimator based on the density variable for both spatial and temporal uniform refinement is shown in Figure \ref{fig:pressurePulseEfficiency}.
Both converge to a value close to one as expected.
We remark that the middle term in Eq. \ref{eq:densityGradientTerms} is zero here since $R_s$ is constant over the domain.
We note that the error estimator is not superconvergent as in \cite{thompson_local_2003}, and that application cases might not reach the converged region of mesh sizes.
We also note that, consistent with \cite{kornmaier_adaptive_2026}, the efficiency index decreases for later time steps due to the accumulation of diffusive errors. 
\FloatBarrier
\subsection{Shock-Bubble Interaction} \label{sec:shockOnBubble}
\begin{figure*}
    \centering
    \begin{minipage}[t]{0.875\textwidth}
    \centering
    \includegraphics[width=\textwidth]{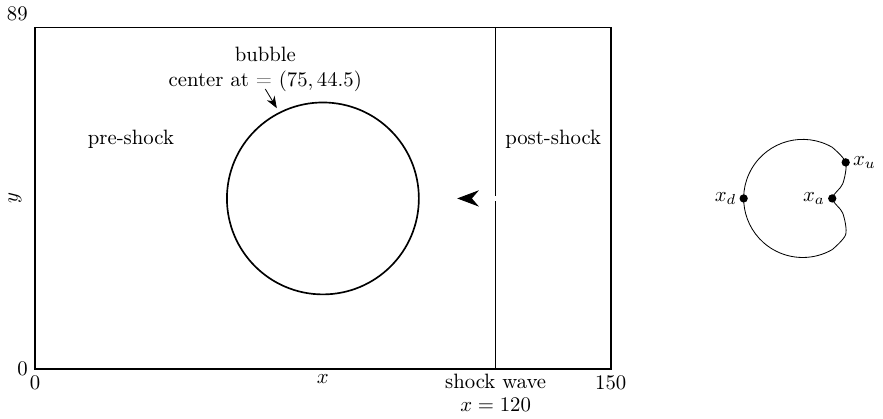}
    \caption{Sketch of the domain and initial conditions (left) and definition of characteristic points on the bubble surface (right). $x_d$, $x_a$, and $x_u$ mark the downstream point, air jet location, and upstream point, respectively.  All lengths are in \unit{\milli \meter}.}
    \label{fig:shockOnBubbleSketch}
    \end{minipage}
\end{figure*}

This two-dimensional test case demonstrates the error indicator's ability to identify regions that need refinement when both a phase boundary and a shock are present. 
The case is inspired by \cite{coralic_finite-volume_2014}, but with a shorter domain and the shock starting closer to the bubble.
In the following, we shift the time variable for all runs so that the shock hits the bubble at $\qty{0}{\milli \second}$ on the finest uniform mesh.
Characteristic point positions are measured as horizontal distance to the rightmost point of the initial helium bubble (see Fig. \ref{fig:shockOnBubbleSketch}).
\subsubsection{Uniform Mesh Refinement Study}
We use results from a simulation on a uniform fine D-PST mesh as a reference.
We note that, without shock-capturing terms in Equation \ref{eq:weakDC} as in \cite{bazilevs_gas_2021}, the shock velocity is underestimated.

\begin{figure*}
    \centering
    \begin{minipage}[t]{0.875\textwidth}
    \centering
    \includegraphics[width=0.45\linewidth]{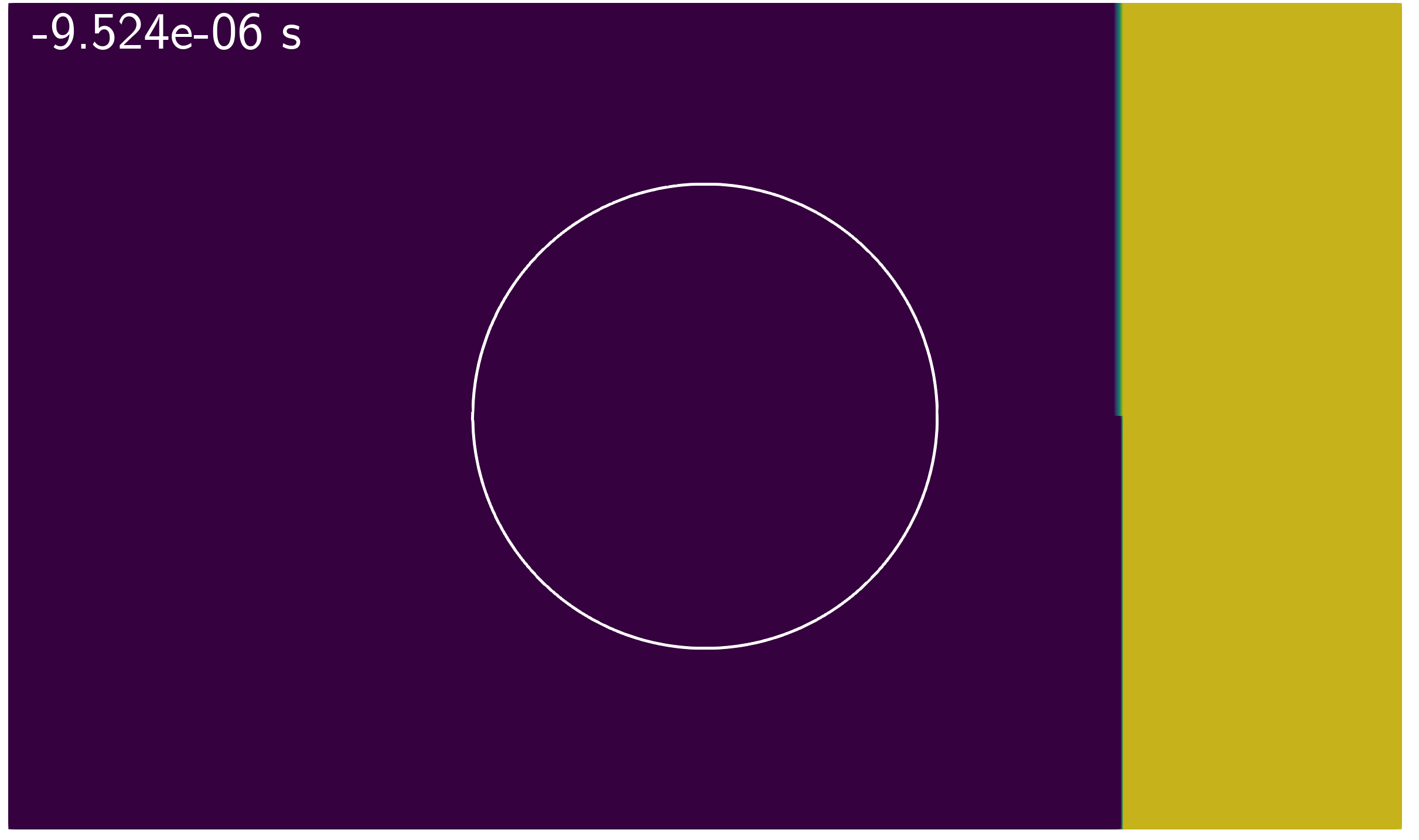}
    \includegraphics[width=0.45\linewidth]{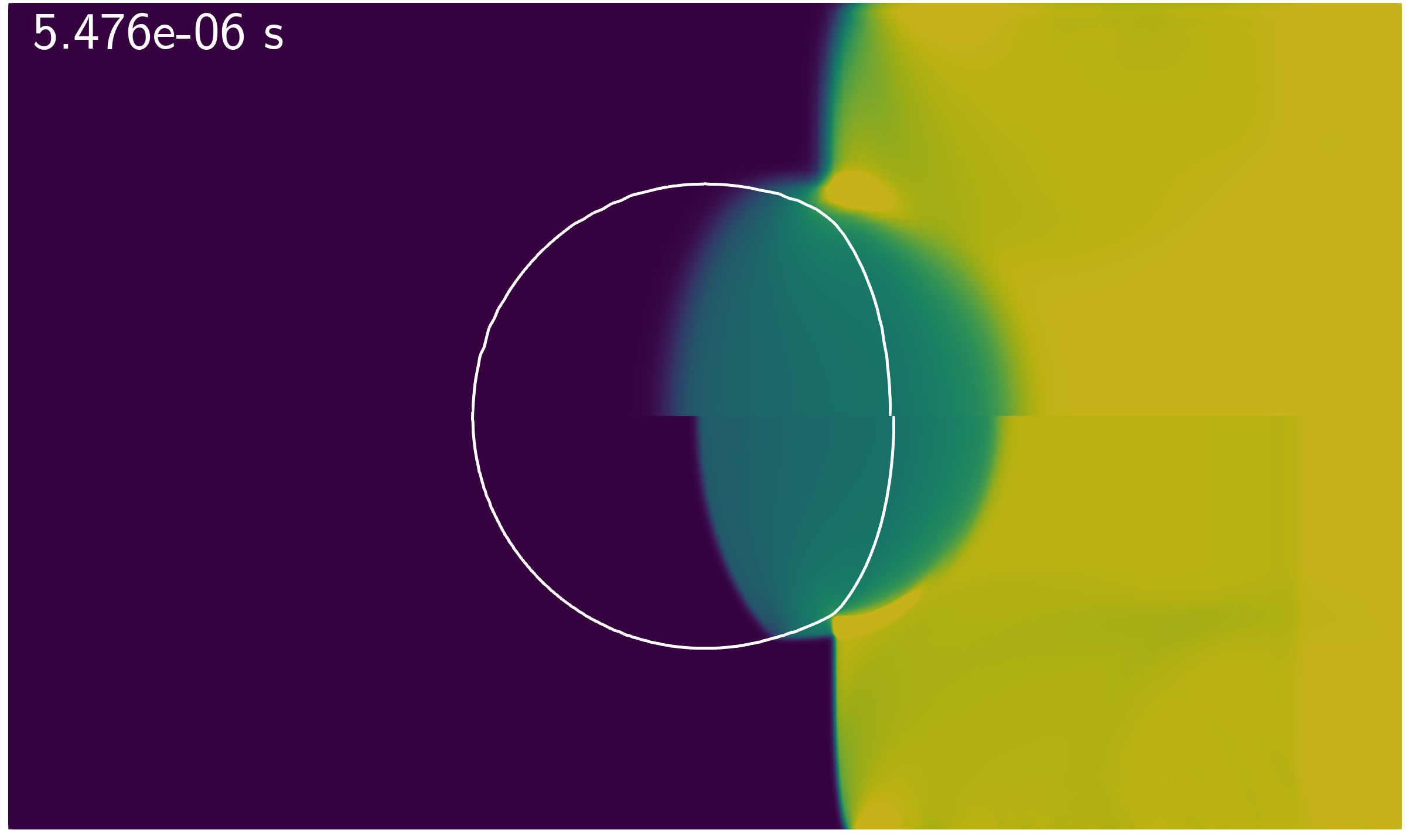}

    \includegraphics[width=0.45\linewidth]{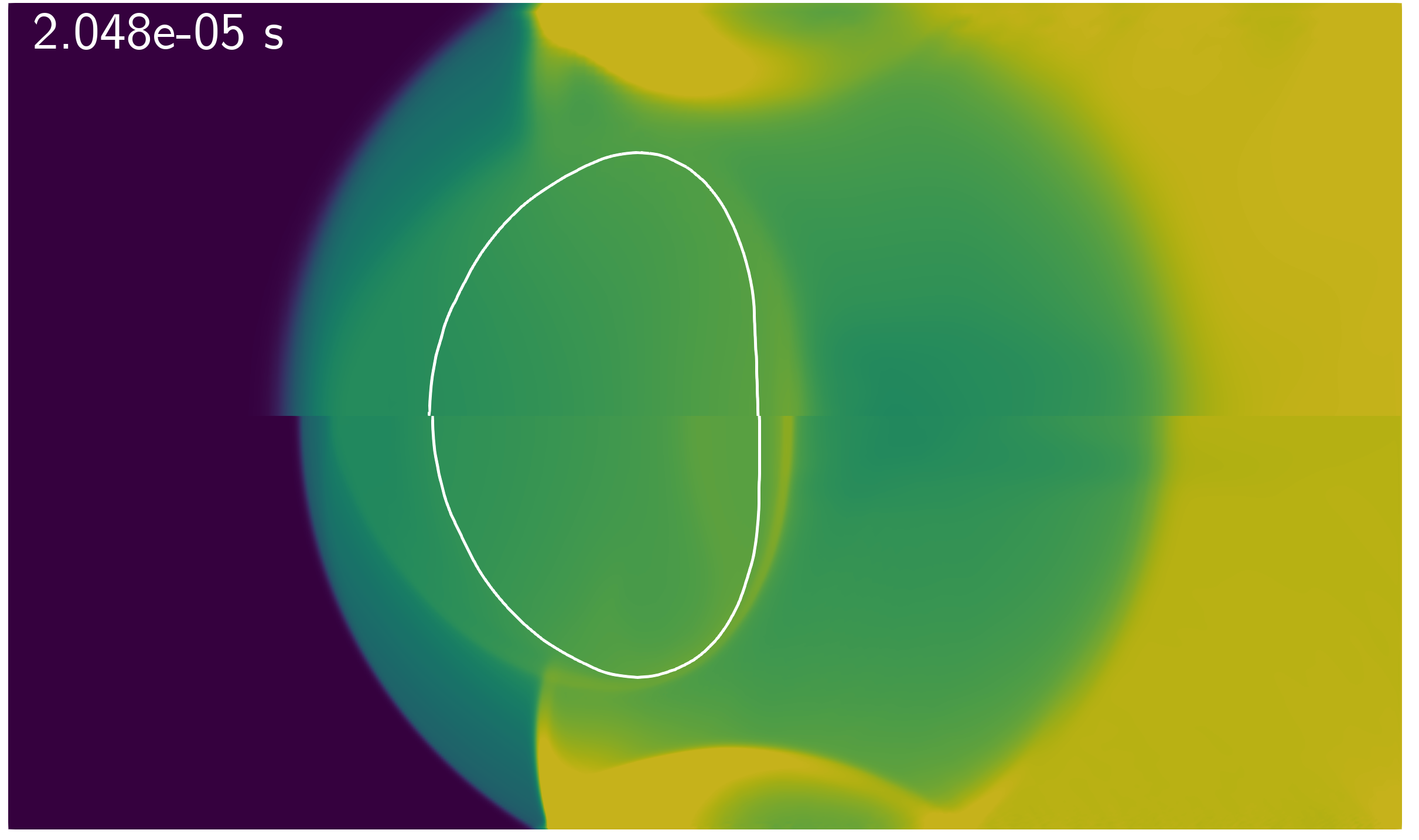}
    \includegraphics[width=0.45\linewidth]{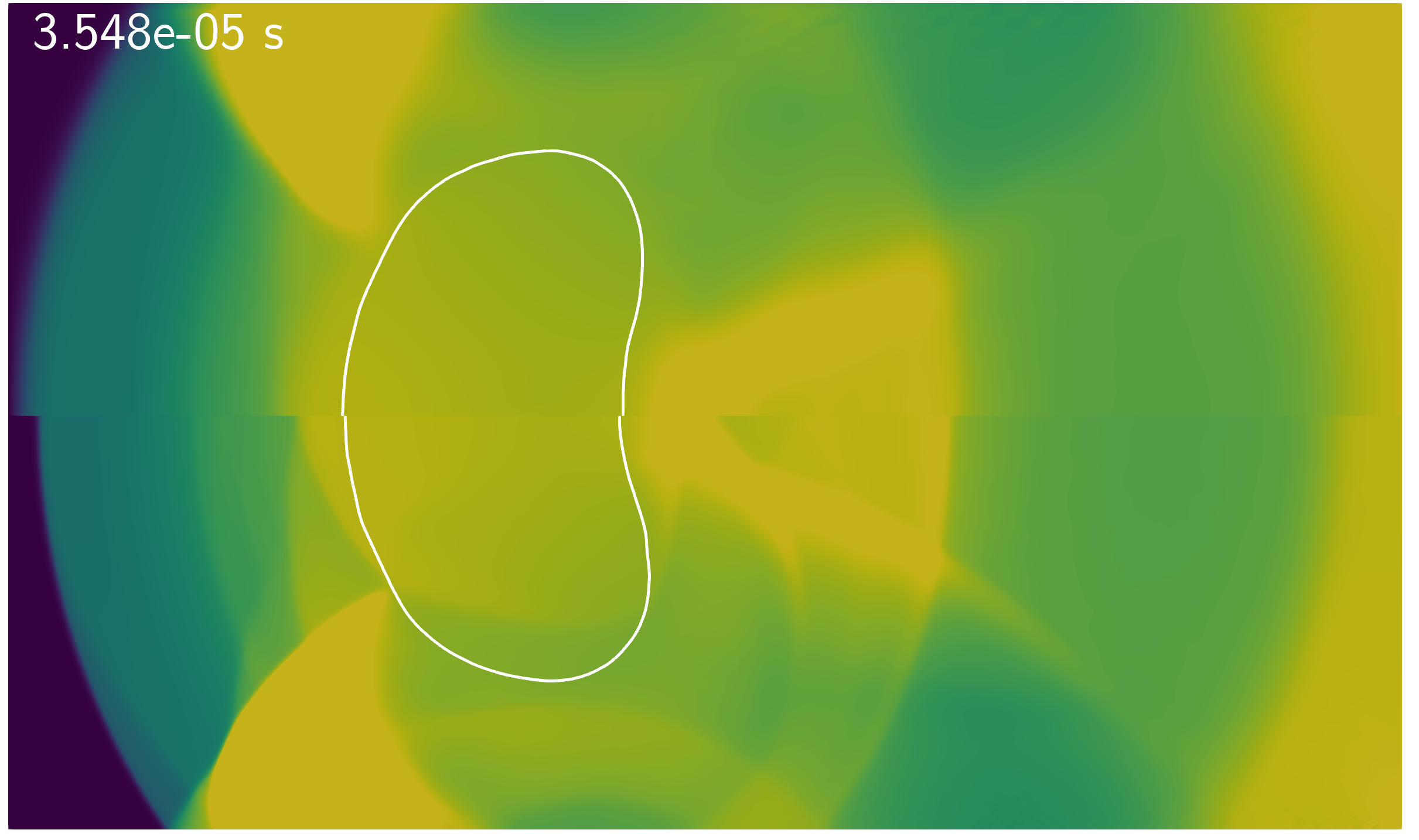}

    \includegraphics[width=0.75\linewidth]{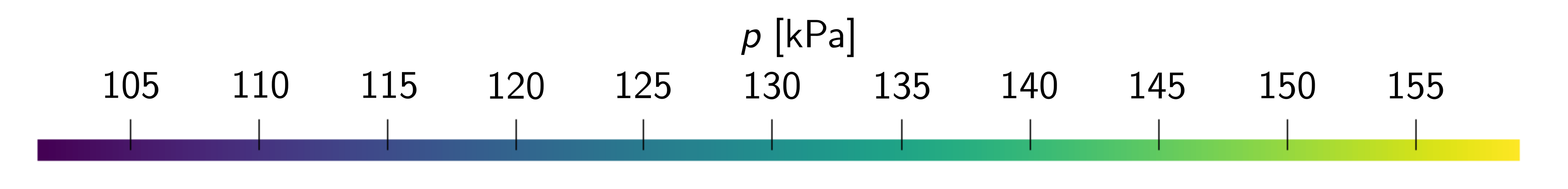}
    \caption{Shock-bubble interaction test case at four instances starting with initial condition (top left) with pressure from blue to yellow, helium bubble interface in white, coarse mesh solution on each top half, fine mesh solution on each bottom half.}
    \label{fig:sob-uniformCoarseVsFine}
    \end{minipage}
\end{figure*}

\begin{figure}
\centering
\begin{minipage}[t]{0.875\textwidth}
    \centering
    \includegraphics[width=0.7\textwidth]{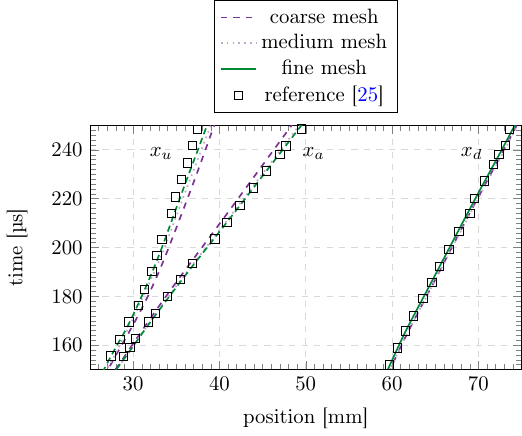}   
    \caption{Characteristic point positions over time for uniform \\ D-PST meshes and reference~\cite{quirk_dynamics_1996}. From left to right: upstream bubble point, air jet position, and downstream bubble point. }
    \label{fig:sob-positionsDPST}
\end{minipage}
\end{figure}

The coarser mesh shows a more diffusive shock compared to the fine mesh (see Fig. \ref{fig:sob-uniformCoarseVsFine}), but on both meshes the qualitative behavior of the shock and bubble surface evolution is captured.
Focusing on the motion of characteristic points of the helium bubble, we note that the motion of the air jet and upstream bubble point is slightly underestimated on all meshes, especially for the coarser ones (see Fig. \ref{fig:sob-positionsDPST}).
\begin{figure}
\centering
\begin{minipage}[t]{0.875\textwidth}
    \centering
    \includegraphics[width=0.7\textwidth]{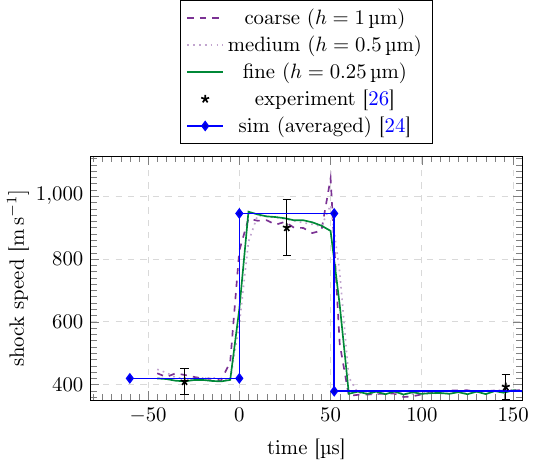}    
    \caption{Shock speed at the center line over time for different uniform mesh sizes and reference. Experimental reference~\cite{haas_interaction_1987} with error bars. Simulated reference~\cite{coralic_finite-volume_2014} with glyphs shown as average values.}
    \label{fig:sob-speedsDPST}
\end{minipage}
\end{figure}
Also, the speeds of the incoming, transmitted, and refracted shock are recovered well for the finest uniform mesh (see Fig. \ref{fig:sob-speedsDPST}).
Since with every uniform refinement of the spatial elements the time step is proportionally decreased, the effort for finer meshes grows exponentially.
\FloatBarrier
\subsubsection{Results with adaptive schemes}
We compare the profile of characteristic point positions and shock speeds for refinement based on the density error estimator with Dörfler marking (\qty{98}{\percent} of global error). 
The fine mesh size is set to the mesh size of the fine uniform mesh $h_\text{fine} = \qty{0.25}{\micro \meter}$, and the coarse element size to $h_\text{coarse} = 10 h_\text{fine}$.
The time period between mesh adaptations is set to $\qty{2.5}{\micro \second}$ for all adaptive schemes.

The temporal resolution is controlled with the refinement parameter $k$.
The D-SSTa scheme solves one time-slab per mesh adaptation, inserting $k-1$ additional nodes in time-refined regions to achieve a temporal element length of $\frac{\qty{2.5}{\micro \second}}{k}$.
The D-PSTa scheme solves $k$ slabs per mesh adaptation, yielding a time slab size of $\frac{\qty{2.5}{\micro \second}}{k}$.
We note that the indicator  $\eta^A_e$ from Sec. \ref{sec:errorIndicator} produces a lower error in refracted velocity for D-SSTa compared to $\eta^B_e$; and vice versa for D-PSTa, so we use $\eta^A_e$ for D-SSTa and $\eta^B_e$ for D-PSTa in the following. 

\begin{figure*}
    \centering
    \begin{minipage}[t]{0.875\textwidth}
    \centering
    \includegraphics[width=\textwidth]{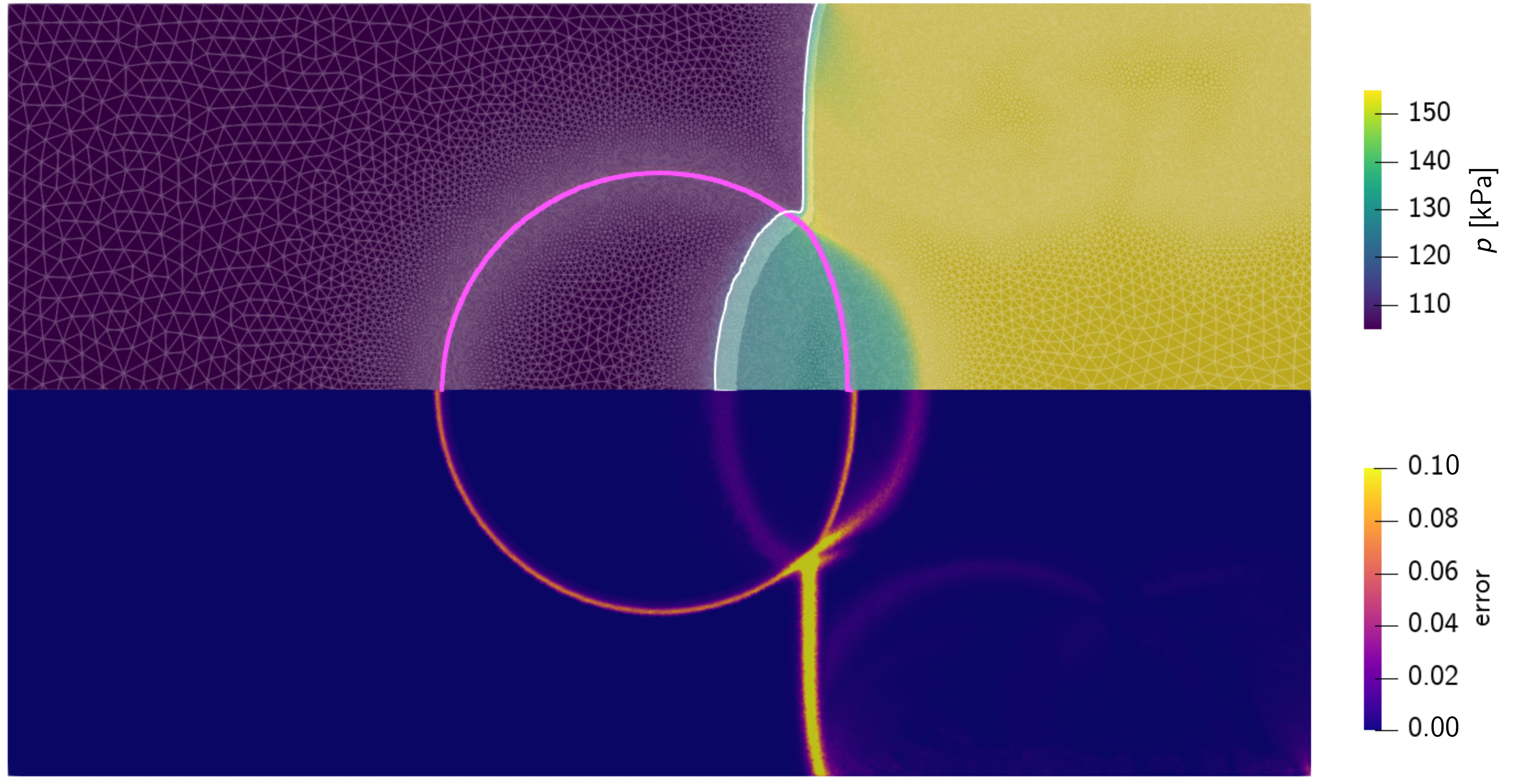}
    \caption{Shock-bubble interaction test case \qty{17.5}{\micro \second} after the shock hits the helium bubble. Top half: pressure from blue to yellow, spatial mesh element edges in white, level-set zero as magenta points, pressure iso-contour for \qty{120}{\kilo\pascal} as white dots. Bottom half: Error indicator $\tilde{\eta}^A_e$ summed up at the end of the time slab, from purple to yellow. }
    \label{fig:rec26PressureVsError}
    \end{minipage}
\end{figure*}

The error indicator successfully marks regions at the transmitted, reflected, and refracted shock, as well as the bubble interface. 
The magnitude of the error indicator at the refracted shock (inside the bubble) is orders of magnitude lower than the transmitted shock (see Fig. \ref{fig:rec26PressureVsError}), so depending on the marking strategy and threshold, this region could be missed by the mesh adaptation scheme.

\begin{figure*}
    \centering
    \begin{minipage}[t]{0.875\textwidth}
    \centering
    \includegraphics[width=\textwidth]{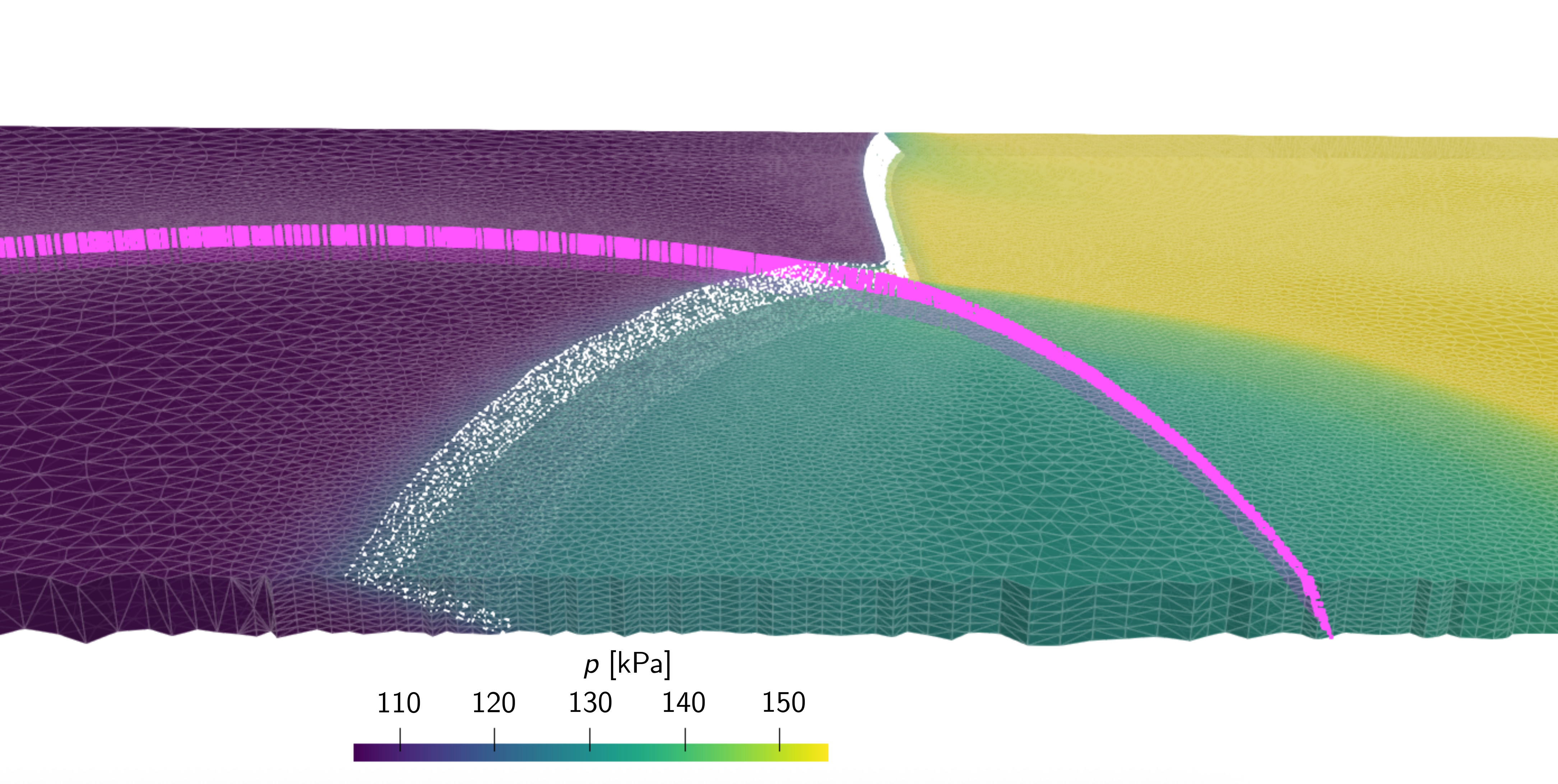}
    \caption{Zoom-in on the upstream part of the helium bubble for half of D-SSTa slab 26 (\qty{17.5}{\micro \second} after the shock hits the bubble) with pressure from blue to yellow, space-time mesh element edges in white, level-set 0 as magenta points, pressure iso-contour for \qty{120}{\kilo\pascal} as white points.}
    \label{fig:zoomInrec26DsstaNe8}
    \end{minipage}
\end{figure*}

Both temporal and spatial refinement are applied in the region of the shock and bubble interface.
Since the gradation of element sizes increases the refined region from the initially marked regions, the refinement scheme captures even the fast-transmitted shock inside the helium bubble (see Fig. \ref{fig:zoomInrec26DsstaNe8}.)

\begin{figure}
\centering
\begin{minipage}[t]{0.875\textwidth}
    \centering
    \includegraphics[width=0.7\textwidth]{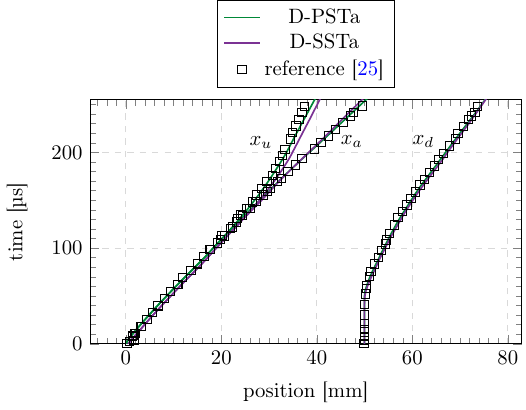}    
    \caption{Characteristic positions over time for simulations with adaptive refinement and reference~\cite{quirk_dynamics_1996}. From left to right: upstream bubble point, air jet position, downstream bubble point. }
    \label{fig:shockOnBubblePosComp}
\end{minipage}
\end{figure}

\begin{figure}
\centering
\begin{minipage}[t]{0.875\textwidth}
    \centering
    \includegraphics[width=0.7\textwidth]{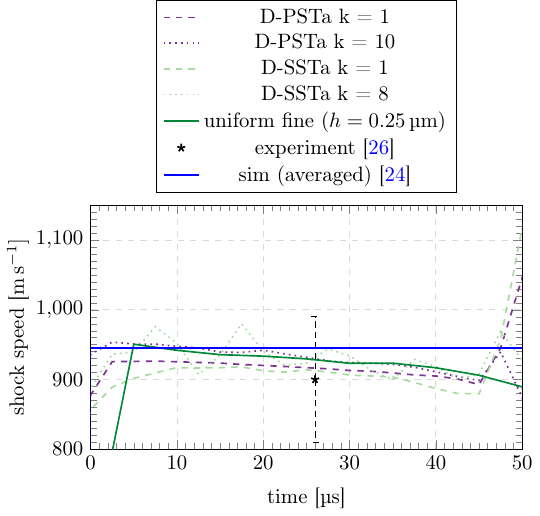}    
    \caption{Shock speed over time for different mesh adaptation schemes and reference. Experimental reference~\cite{haas_interaction_1987} with error bars. Simulated reference~\cite{coralic_finite-volume_2014} with glyphs shown as average values.}
    \label{fig:sob-DSSTa-vels}
\end{minipage}
\end{figure}

Both approaches capture the characteristic positions on the bubble surface over time reasonably well, with some observed lag in the upstream position (see Fig. \ref{fig:shockOnBubblePosComp}).
To discriminate between the mesh adaptation strategies, we compare the speed of the refracted shock and simulation wall time on an Intel Xeon 8468 Sapphire machine with 48 cores.
If the shock moves outside of the refined region of the mesh between two mesh adaptation events, the shock speed is severely underestimated.
An efficient and accurate combination of error estimator, marking strategy, mesh adaptation frequency, and fine and coarse element size is therefore difficult to find.
Both D-SSTa and D-PSTa refinement schemes reach the shock velocity profiles of the uniform fine mesh, with coarser temporal discretizations underestimating shock speed inside the helium bubble (see Fig. \ref{fig:sob-DSSTa-vels}).
\begin{figure}
\centering
  \begin{minipage}[t]{0.875\textwidth}
    \centering
    \includegraphics[width=0.7\textwidth]{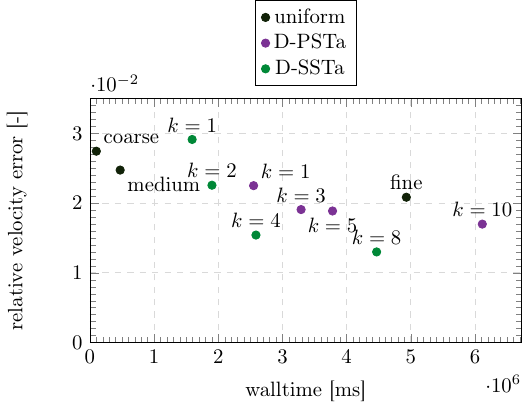}    
    \caption{Error in refracted shock speed versus wall clock time on 48 cores. The time for the finest uniform run was interpolated from 96 to 48 cores, assuming perfect scaling.}
    \label{fig:sob-speedVsEffort}
  \end{minipage}
\end{figure}
With the D-SSTa approach, we reach a reduced velocity error of the uniform fine mesh in about half the spent compute hours (see Fig. \ref{fig:sob-speedVsEffort}).
The D-PSTa approach also reduces velocity error with fewer compute hours spent compared to a uniform mesh.
We note that our implementation (and thus, the wall time measurement) includes several mesh operations for diagnostic purposes, so an even faster time-to-solution is possible for D-SSTa and D-PSTa approaches.
\FloatBarrier
\subsection{Three-Dimensional Rising Bubble}
\begin{figure}[h]
\centering
\begin{minipage}[t]{0.875\textwidth}
    \centering
    \includegraphics[width=0.45\textwidth]{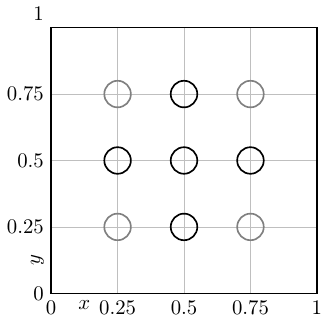} 
    \caption{Starting positions of the air bubbles for the upper layer ($z=1.25$) in gray  and the lower layer ($z=1.0$) in black.}
    \label{fig:bubblePositions}
\end{minipage}
\end{figure}

To demonstrate the D-SSTa method on a three-dimensional test case with a four-dimensional space-time mesh, we compute a cluster of nine rising bubbles as described in \cite{vorspohl_coupled_2026}, with bubble initial positions according to Fig. \ref{fig:bubblePositions}.
In contrast to the reference and the benchmark paper, we apply the source term for gravitational forces in the whole domain, and not just within the bubble, and initialize the pressure with a hydrostatic pressure field for the re-scaled gravity field with $\vec{g} = [0,0,-9]\unit{\meter \per \second \squared}$.
The bubbles' buoyancy results from the difference in density, here controlled by the density ratio of $\frac{1}{10}$.

The material values are chosen as in Tab.~\ref{tab:bubbleClusterMaterial}.
\begin{table}[h]
\centering
\begin{minipage}[t]{0.875\textwidth}
    \centering
    \caption{Material properties for the ideal gas law of the two phases in the rising bubble cluster test case.}
    \begin{tabular}{p{1.4cm}p{2.0cm}p{1.4cm}p{1.4cm}}
    \hline\noalign{\smallskip}
     property & liquid & gas & unit\\
    \noalign{\smallskip}\hline\noalign{\smallskip}      
        $c_v (\gamma -1)$ &  2.500 & 0.25 & \unit{\joule \per \kilogram \per \kelvin}\\
        $\gamma$ & 1.4 & 1.4 & -\\
        $Pr$ & 0.71 & 0.71 & -\\
        $\mu$ &  0.2710523709 & 2.710523709 &\unit{\meter \squared \per \second}\\
        \noalign{\smallskip}\hline\noalign{\smallskip}
    \end{tabular}
    \label{tab:bubbleClusterMaterial}
\end{minipage}
\end{table}
Compared to the reference, the coarse background mesh size ($h_\text{max} =\frac{1}{20} \unit{\meter}$) and fine mesh size ($h_\text{min} = \frac{1}{200}\unit{\meter}$) are coarser.
As frequent mesh adaptation leads to projection errors and thus mass loss in the bubbles, we reduce the mesh adaptation frequency to once every four time slabs, with $k=3$ within each time slab and a time slab thickness of $\Delta t = \qty{1.0e-2}{\second}$. 

\begin{figure*}[h]
    \centering
    \begin{minipage}[t]{0.875\textwidth}
    \centering
    \includegraphics[width=0.95\textwidth]{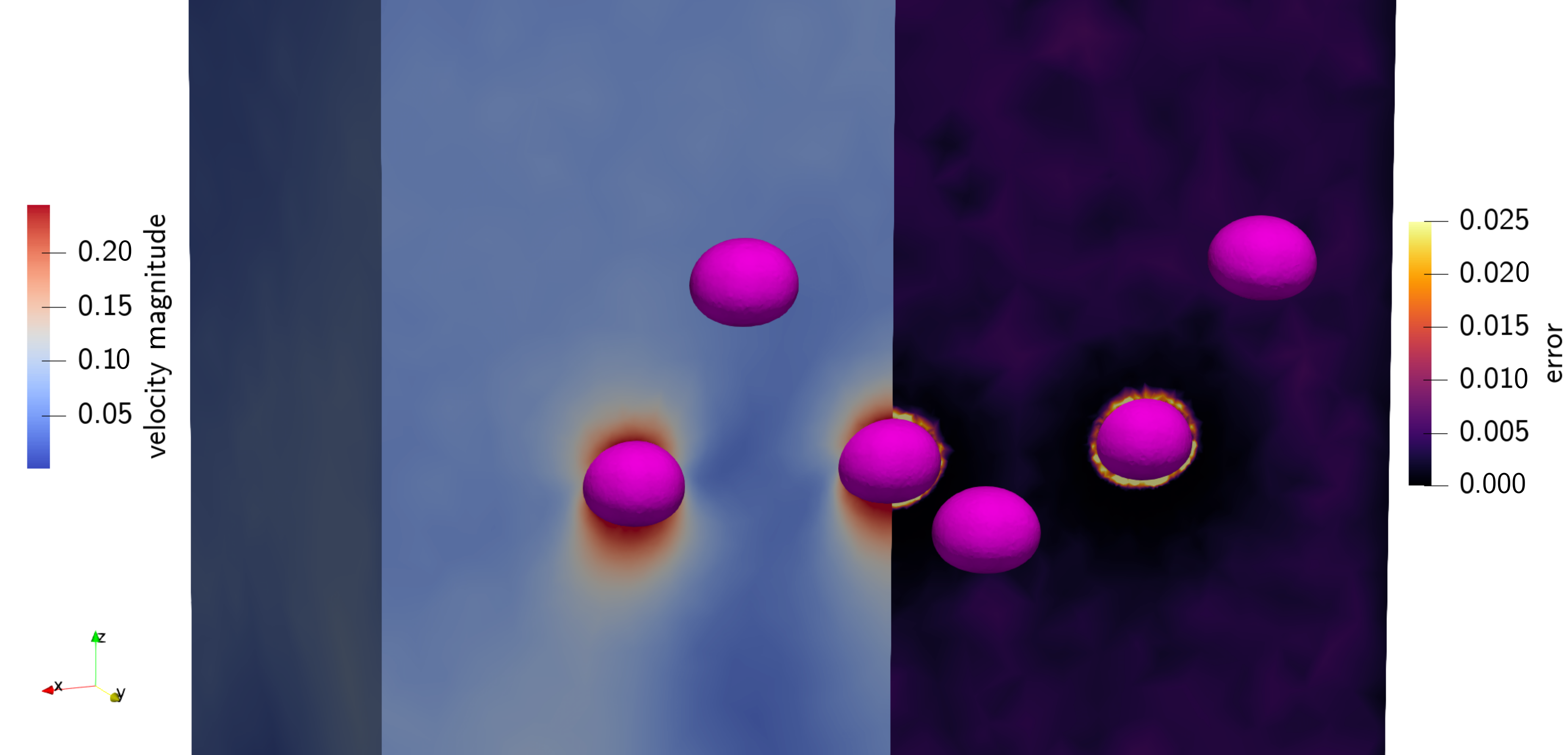}
    \caption{Zoom in on the middle section of the back of the computational domain after $\qty{0.2}{\second}$ with the level-set zero iso-contour in magenta, velocity magnitude from blue to red on the left half, and the local error indicator from black to yellow on the right half. }
    \label{fig:risingBubbleClusterError}
    \end{minipage}
\end{figure*}

The local error indicator is elevated in the region around the bubble interfaces (see Fig. \ref{fig:risingBubbleClusterError}), even though the jump in specific gas constant and density ratio is lower than in the previous case.
With $0.98$ Dörfler marking, most of the elements in the domain are marked for refinement, which is counterproductive for reducing the computational work.
With $0.35$ Dörfler marking, only nodes near the bubble interfaces are marked, but not all of them. 
This dependence on the marking parameter makes the method less robust than marking based on the level-set field, which would have sufficed for this case without shocks.
Nevertheless, this shows that the density-based ZZ error estimator can be used to adaptively refine two-phase flow simulations.

The refined mesh element count peaks at $\qty{8200738}{}$ elements after three mesh adaptation iterations and only $\qty{630150}{}$ nodes for the space-time mesh.
This large ratio of elements to nodes is consistent with \cite{von_danwitz_simplex_2019}.

\begin{table}[h]
\centering
\begin{minipage}[t]{0.875\textwidth}
    \centering
    \caption{Timings for different parts of the mesh adaptation (0.35 Dörfler marking).}
    \begin{tabular}{p{1.4cm}p{1.0cm}p{1.4cm}p{1.4cm}p{1.4cm}}
    \hline\noalign{\smallskip}
    - & 4D mesh generation & partitioning & spatial mesh adaptation & projection\\
    \noalign{\smallskip}\hline\noalign{\smallskip}      
        time (\unit{\second}) & $\qty{3.24E+03}{}$ &  $\qty{3.62E+02}{}$ & $\qty{6.04E+02}{}$ &$\qty{6.62E+02}{}$ \\
        relative to solver call ($\%$) & $\qty{8.43}{}$ &  $\qty{0.94}{}$ & $\qty{1.57}{}$ &$\qty{1.73E+00}{}$ \\
    \end{tabular}
    \label{tab:remeshingTimings}
\end{minipage}
\end{table}

Even though the mesh adaptation process adds additional computing time, the additional overhead is still much lower than the time spent on the solver call (see Tab. \ref{tab:remeshingTimings}).

\newpage

\section{Conclusions}\label{sec5}
We presented a novel, easy-to-compute Zienkiewicz-Zhu-like error estimator for space-time discretizations of compressible two-phase flow.
The estimator was applied to a pressure pulse problem and to a two-dimensional shock-bubble interaction test case.
Two refinement schemes using the new estimator were presented, and both show a reduction in simulation wall times while increasing accuracy with appropriate settings.
The estimator was also confirmed to work for a three-dimensional test case with a low density ratio between the two phases.

We used a heuristic for the next time step that introduces a lag between the moving solution and the refined region. 
A cheap predictor based on, e.g., solution characteristics could improve this lagging behavior.
Additionally, the ideal weighting of spatial and temporal components of the error estimator, as well as individual terms and combinations with other error estimators, could be investigated to allow for more aggressive marking strategies.
The workflow can be extended to anisotropic refinement with an appropriate metric definition.
Further algorithmic improvements could reduce the simulation wall time compared to the presented results.

\subsection*{Acknowledgments}
The authors gratefully acknowledge the computing time provided to them at the NHR Center NHR4CES at RWTH Aachen University (project ID p0024828).
This is funded by the Federal Ministry of Research, Technology and Space, and the state governments participating on the basis of the resolutions of the GWK for national high-performance computing at universities (\url{www.nhr-verein.de/unsere-partner}). 
Furthermore, this work was funded by the Deutsche Forschungsgemeinschaft (DFG, German Research Foundation) - Project-ID 525069572 - TRR402.





\bibliographystyle{unsrt}
\bibliography{ZotLibrary-short}



\end{document}